\documentclass[aps,prd,reprint,superscriptaddress,nofootinbib,longbibliography]{revtex4-2}

\usepackage{amsmath}
\usepackage{amssymb}
\usepackage{amsfonts}
\usepackage{bm}
\usepackage{slashed}

\usepackage{graphicx}
\usepackage{dcolumn}
\usepackage{booktabs}

\usepackage{xcolor}
\usepackage[
colorlinks=true,
linkcolor=blue,
citecolor=blue,
urlcolor=blue
]{hyperref}

\begin{document}
	
	\title{Dark Photon Searches and Dark Matter Constraints
		across Laboratory and Astrophysical Scales}

	\author{A. W. Romero Jorge}
	\email{jorge@itp.uni-frankfurt.de}
	\affiliation{
		Frankfurt Institute for Advanced Studies (FIAS),
		Ruth-Moufang-Str. 1, 60438 Frankfurt am Main, Germany
	}
	\affiliation{
		Institut f\"ur Theoretische Physik, Goethe University Frankfurt,
		Max-von-Laue-Str. 1, 60438 Frankfurt am Main, Germany
	}
	\affiliation{
		Helmholtz Research Academy Hessen for FAIR (HFHF),
		GSI Helmholtz Center for Heavy Ion Physics,
		Campus Frankfurt, 60438 Frankfurt am Main, Germany
	}
	
	\author{L. Sagunski}
	\affiliation{
		Institut f\"ur Theoretische Physik, Goethe University Frankfurt,
		Max-von-Laue-Str. 1, 60438 Frankfurt am Main, Germany
	}
	
	\author{Guan-Wen Yuan}
	\affiliation{
		Department of Astronomy, School of Physical Sciences,
		University of Science and Technology of China,
		Hefei, Anhui 230026, China
	}
	\affiliation{
		School of Astronomy and Space Science,
		University of Science and Technology of China,
		Hefei, Anhui 230026, China
	}
	
	\author{T. Song}
	\affiliation{
		GSI Helmholtzzentrum f\"ur Schwerionenforschung GmbH,
		Planckstrasse 1, 64291 Darmstadt, Germany
	}
	
	\author{E. Bratkovskaya}
	\affiliation{
		Institut f\"ur Theoretische Physik, Goethe University Frankfurt,
		Max-von-Laue-Str. 1, 60438 Frankfurt am Main, Germany
	}
	\affiliation{
		Helmholtz Research Academy Hessen for FAIR (HFHF),
		GSI Helmholtz Center for Heavy Ion Physics,
		Campus Frankfurt, 60438 Frankfurt am Main, Germany
	}
	\affiliation{
		GSI Helmholtzzentrum f\"ur Schwerionenforschung GmbH,
		Planckstrasse 1, 64291 Darmstadt, Germany
	}
	
	\date{\today}

\begin{abstract}
We investigate a vector-portal dark sector in which a
kinetically mixed dark photon $U$ couples to Standard Model
particles and a stable dark matter candidate.
Using the Parton--Hadron--String Dynamics (PHSD) transport
approach, we study dark photon production through hadronic
decays and partonic annihilation, followed by the dielectron
decay channel $U\to e^+e^-$.
We derive theoretical upper limits on the kinetic mixing
parameter $\varepsilon^2$ in both the visible
($m_U<2m_\chi$) and invisible ($m_U>2m_\chi$) regimes,
accounting for the suppression of the dielectron branching
ratio.
For Dirac fermion, Majorana fermion, and complex scalar
dark matter, we calculate velocity-dependent self-interaction
cross sections using \textsc{CLASSICS} and compare them with
astrophysical constraints from dwarf galaxies, galaxy groups,
and clusters.
Complementary thermal relic targets are obtained with
\textsc{ReD-DeLiVeR} by requiring
$\Omega_{\rm DM}h^2\simeq0.12$.
Combining these results, we identify regions of the
$(m_\chi,m_U)$ parameter space compatible with the
adopted laboratory, astrophysical, and cosmological
requirements, together with representative benchmark
scenarios.
Our analysis highlights the complementarity of heavy-ion
dilepton measurements, dark matter self-interactions,
and cosmological observations in constraining
vector-portal dark matter.
	
\end{abstract}

\maketitle

\section{Introduction}
Dark matter (DM) accounts for approximately one quarter of
the cosmic energy budget, although its microscopic nature
remains unknown~\cite{Planck:2018vyg}. Self-interacting
dark matter (SIDM) may alleviate small-scale structure
tensions, while thermal freeze-out relates the relic
abundance to DM annihilation
\cite{Tulin:2017ara,Kolb:1990vq}.

We consider a dark photon $U$ associated with a broken
$U(1)'$ symmetry and kinetically mixed with the Standard
Model (SM)~\cite{Holdom:1985ag,Alexander:2016aln}.
Building on previous PHSD studies
\cite{Schmidt:2021hhs,Bratkovskaya:2022cch,Jorge:2025gph},
we combine heavy-ion dilepton constraints with
astrophysical self-interactions and thermal relic
requirements. These observables probe complementary
aspects of the vector portal, extending from mediators
accessible through $U\to e^+e^-$ to lighter masses
relevant for SIDM.

\begin{figure*}
\centering
\includegraphics[width=0.93\textwidth]{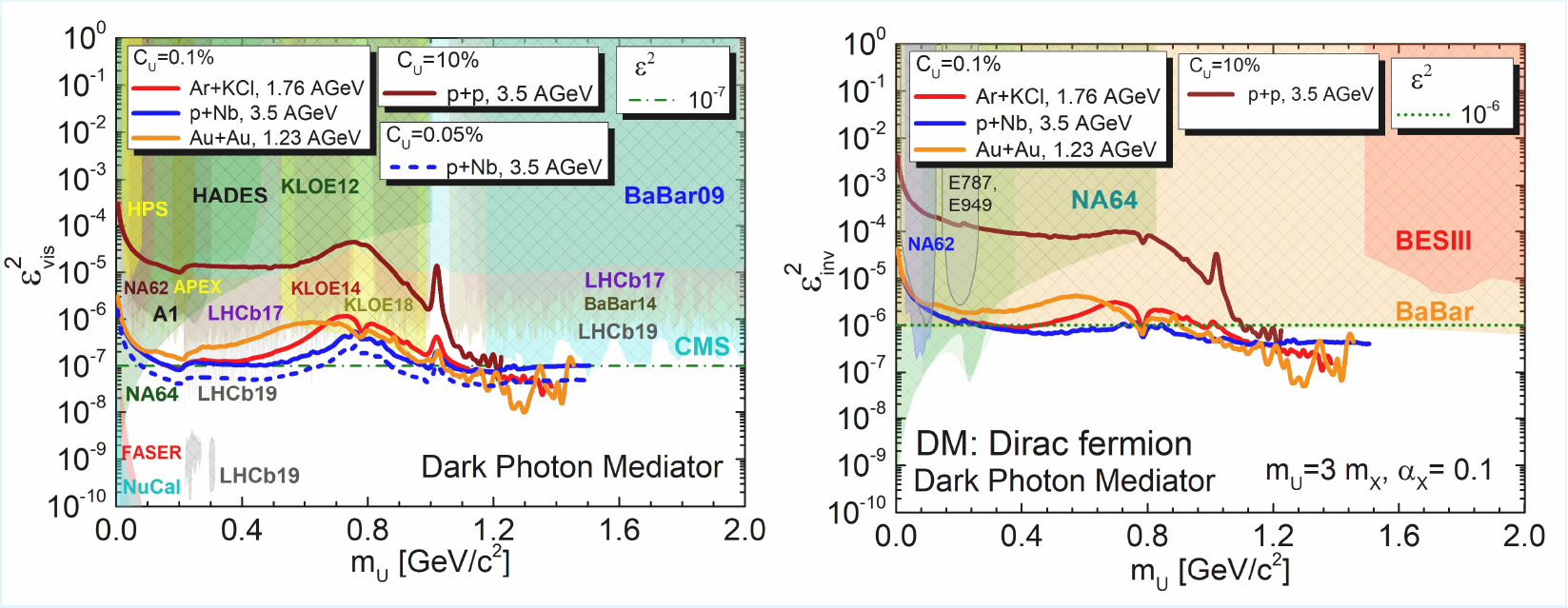}
\caption{PHSD upper limits on the kinetic mixing in the visible (left) and invisible (right) regimes for $p+p$, $p+\mathrm{Nb}$, $\mathrm{Ar}+\mathrm{KCl}$, and $\mathrm{Au}+\mathrm{Au}$ collisions at SIS energies, compared with experimental upper limits. The PHSD curves correspond to the surplus parameters
$C_U$ specified in the figure legend; the invisible example assumes Dirac DM. The observable signal is $U\to e^+e^-$. }
\label{fig:eps_phsd}
\end{figure*}

\subsection{The PHSD transport approach}

The Parton--Hadron--String Dynamics (PHSD) approach is a
microscopic off-shell transport model describing the
hadronic and partonic evolution of relativistic
heavy-ion collisions
\cite{Cassing:2008sv,Cassing:2009vt,Bratkovskaya:2011wp}.
It is based on transport equations derived from the
Kadanoff--Baym formalism
\cite{Cassing:1999wx,Juchem:2004cs}.
The partonic phase is modeled using the Dynamical
Quasi-Particle Model (DQPM), constrained by lattice-QCD
thermodynamics~\cite{Cassing:2007yg,Moreau:2019vhw}.
PHSD includes dilepton production from hadronic decays,
bremsstrahlung, partonic processes, and correlated
heavy-flavor decays
\cite{Linnyk:2015rco,Jorge:2025gph}.
These sources provide the SM baseline for dark photon
searches.

\section{Dark photon and dilepton constraints}
At energies well below the electroweak scale, the
interactions of the dark photon can be expressed as
\begin{equation}
\mathcal{L}_{\rm int}
=
-\varepsilon e A'_\mu J_{\rm EM}^{\mu}
-g_\chi A'_\mu J_\chi^\mu,
\label{eq:lagrangian}
\end{equation}
where $\varepsilon$ parametrizes the effective
electromagnetic coupling and
$\alpha_\chi=g_\chi^2/(4\pi)$ determines the
dark-sector interaction strength. We study Dirac fermions, Majorana fermions with an axial current, and complex scalars. The charged-lepton partial width is
\begin{equation}
\Gamma_{\ell\ell}=\frac{\alpha\varepsilon^2m_U}{3}
\left(1+\frac{2m_\ell^2}{m_U^2}\right)
\sqrt{1-\frac{4m_\ell^2}{m_U^2}}.
\label{eq:gamma_ee}
\end{equation}
The invisible width depends on the DM spin and opens at $m_U=2m_\chi$. Consequently,
\begin{equation}
\operatorname{Br}(U\to e^+e^-)=
\frac{\Gamma_{ee}}{\Gamma_{\rm vis}+\Gamma_{\rm inv}},
\quad \Gamma_{\rm inv}=0\ \ (m_U<2m_\chi).
\label{eq:br}
\end{equation}

For the three DM candidates, the invisible widths above threshold are

\begin{align}
\Gamma_{\rm D}&=\frac{\alpha_\chi m_U}{3}(1+2r_\chi^2)\sqrt{1-4r_\chi^2},\nonumber\\
\Gamma_{\rm M}&=\frac{\alpha_\chi m_U}{6}(1-4r_\chi^2)^{3/2},\nonumber\\
\Gamma_{\rm S}&=\frac{\alpha_\chi m_U}{12}(1-4r_\chi^2)^{3/2},
\label{eq:widths}
\end{align}

where $r_\chi=m_\chi/m_U$ and D, M, and S denote Dirac, Majorana, and scalar DM. The different threshold powers lead to different suppressions of the visible decay probability. Here, ``invisible regime'' describes the opening of a dark decay channel; the PHSD observable remains $U\to e^+e^-$.

The decay widths discussed above determine the probability
that a produced dark photon contributes to the observable
dielectron spectrum. To translate this probability into
constraints on the kinetic mixing parameter, we need
predictions for both dark photon production and the
Standard Model dielectron background. These quantities
are evaluated within the PHSD transport approach.

In the PHSD, we implement the dark photon production via  $\pi^0,\eta,\eta'\to\gamma U$, $\omega\to\pi^0U$, $\Delta\to NU$, $\rho,\omega,\phi\to U$, $K^+\to\pi^+U$, and $q\bar q\to U$ (see details in Ref. \cite{RomeroJorge:2026jdq}). The SM baseline includes light-meson Dalitz and vector-meson decays, baryon-resonance radiation, bremsstrahlung, partonic dileptons, and correlated heavy-flavor contributions. The additional $U$ signal is evaluated in invariant-mass bins of $\Delta M=10$\,MeV. Its contribution is required not to exceed a prescribed fraction $C_U$ of the PHSD SM yield; thus $C_U$ is a chosen surplus criterion rather than a statistical confidence level derived from a likelihood fit. In the approximation of fixed $U\to e^+e^-$ branching fraction, the corresponding bin-wise bound is
\begin{equation}
\varepsilon^2_{\rm lim} \simeq C_U
\frac{\mathrm d N_{\rm SM}/\mathrm d M}
{\mathrm d N_{U,\varepsilon^2=1}/\mathrm d M}.
\label{eq:epslim}
\end{equation}

Figure~\ref{fig:eps_phsd} illustrates the projected sensitivity of PHSD-based dielectron analyses to the kinetic mixing. The constraints depend on the experimental precision encoded in $C_U$, while opening of the dark channel suppresses the dielectron branching fraction. The dependence on $m_\chi$ and $\alpha_\chi$ is therefore essential when comparing an invisible scenario with laboratory limits. The plots display, among other choices, $C_U=0.1\%$ and $10\%$ in the systems identified in the legend. A smaller assumed surplus corresponds to a stronger projected bound, provided the SM baseline and signal normalization are fixed. Because invisible decays reduce $\operatorname{Br}(U\to e^+e^-)$, limits inferred from dielectrons must not be identified directly with the sensitivity of experiments searching for missing energy.

While dilepton measurements probe the mediator
coupling to SM particles, dark matter self-interactions
provide complementary constraints on $\alpha_\chi$,
$m_U$, and $m_\chi$. We investigate these constraints
using astrophysical observations.

\section{Self-interacting dark matter}
The same mediator induces the nonrelativistic Yukawa potential
\begin{equation}
V(r)=\pm\frac{\alpha_\chi}{r}e^{-m_Ur},
\label{eq:yukawa}
\end{equation}
where the signs correspond to repulsive and attractive
interactions. We use \textsc{CLASSICS}
\cite{Colquhoun:2020adl} to calculate velocity-dependent
transport cross sections, accounting for the appropriate
spin statistics. Momentum-transfer and viscosity cross
sections are used for distinguishable and identical
particles, respectively. Following
Ref.~\cite{Fischer:2023lvl}, the effective halo
cross section is defined as
\begin{equation}
\sigma_{\rm eff}=\frac32
\frac{\langle\sigma_V(v)v^5\rangle}{\langle v^5\rangle},
\label{eq:sigmaeff}
\end{equation}
with averages taken over a Maxwell--Boltzmann distribution of relative velocities and $\sigma_V$ is the viscosity cross-section \cite{Fischer:2023lvl}.

\begin{figure*}
\centering
\includegraphics[width=0.49\textwidth]{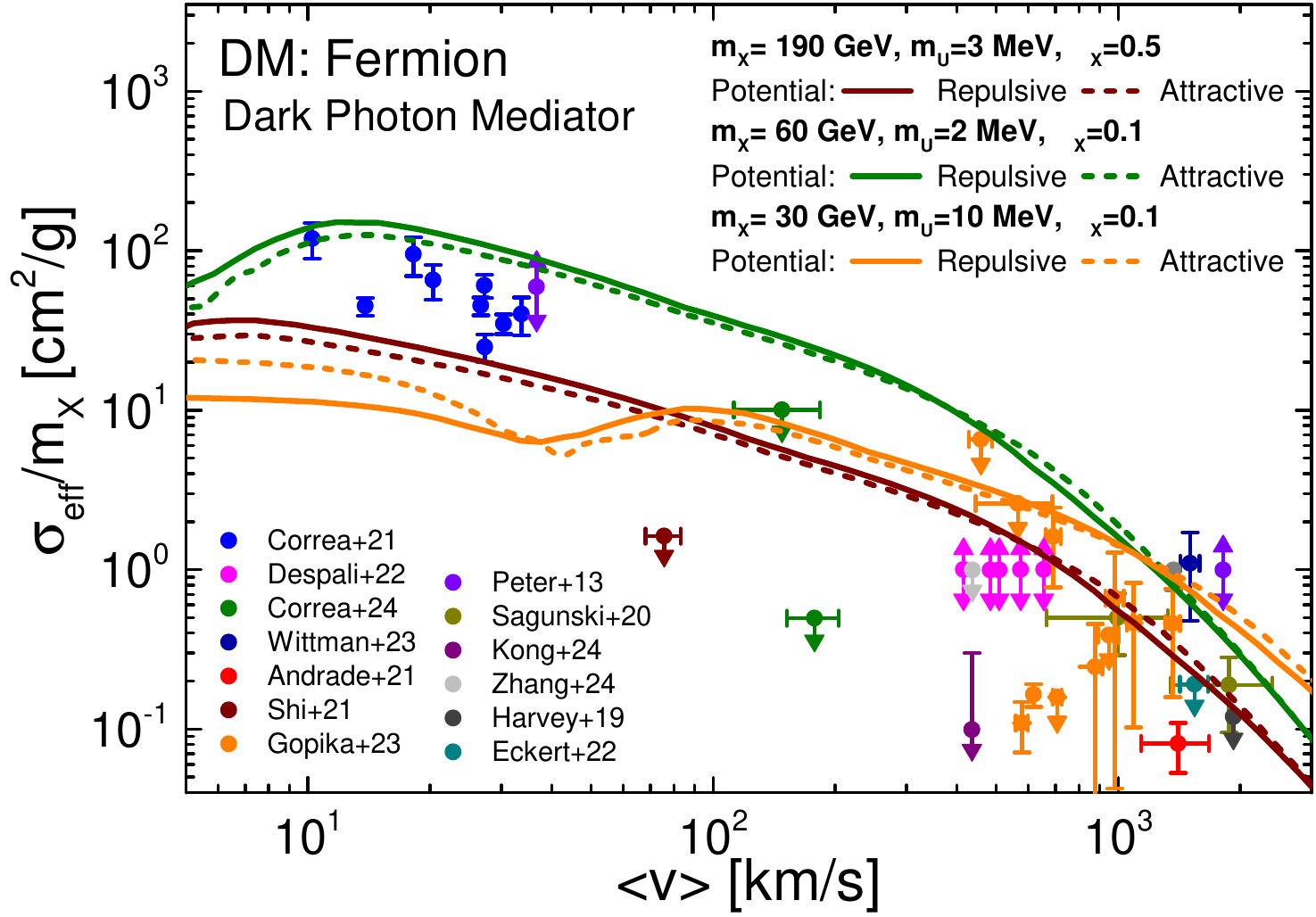}\hfill
\includegraphics[width=0.49\textwidth]{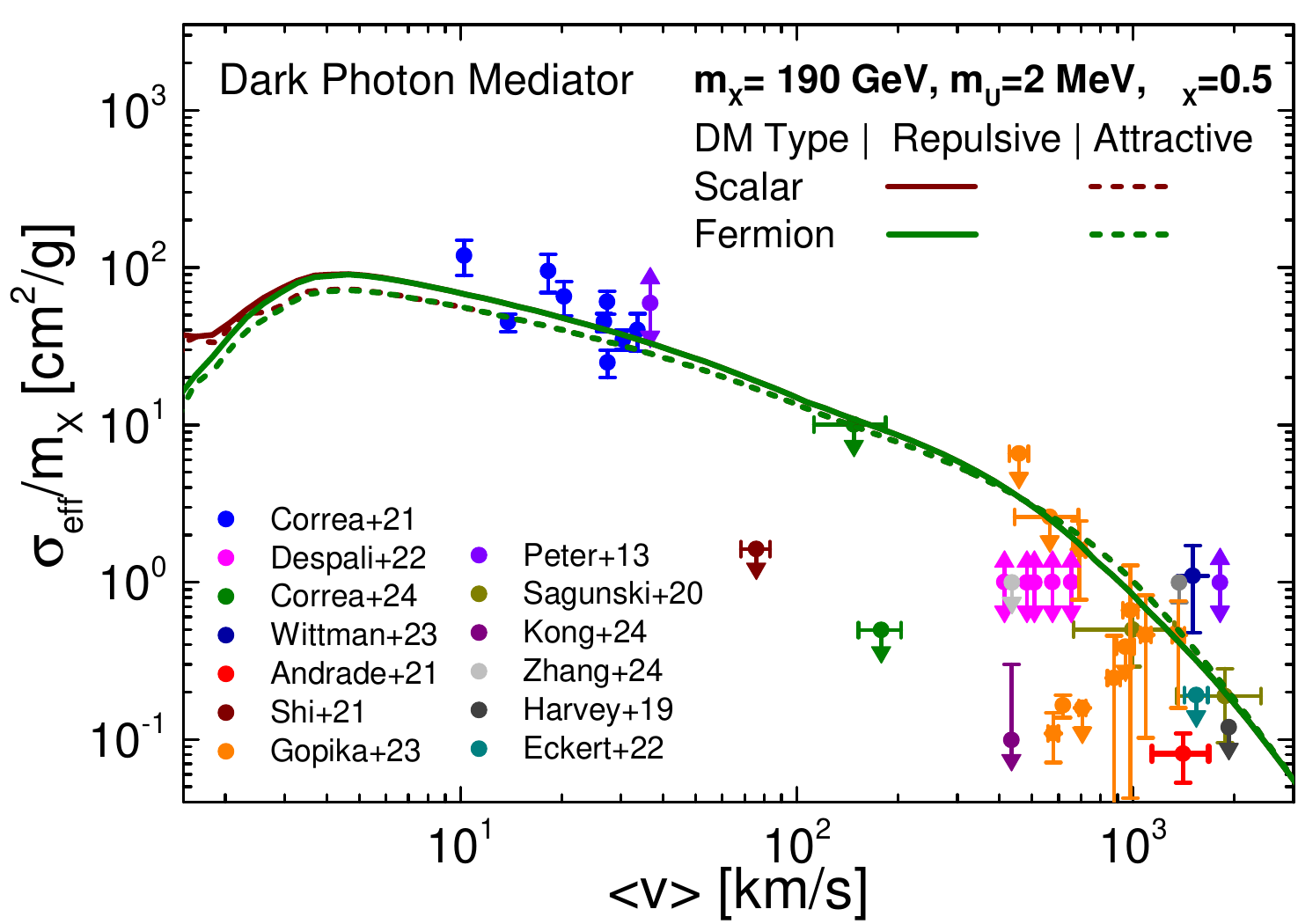}
\caption{Effective self-interaction cross section per unit DM mass as a function of mean relative velocity. Left: Dirac-DM predictions for benchmark Yukawa interactions and both potential signs. Right: fermionic and scalar cases for $(m_\chi,m_U,\alpha_\chi)=(190\,\mathrm{GeV},2\,\mathrm{MeV},0.5)$. Points show astrophysical inferences and constraints compiled in Ref.~\cite{Fischer:2023lvl}. Calculations use \textsc{CLASSICS}~\cite{Colquhoun:2020adl}.}
\label{fig:sidm}
\end{figure*}

Figure~\ref{fig:sidm} shows that light mediators can
produce sizeable self-interactions,
$\sigma_{\rm eff}/m_\chi\sim
0.1$--$10\,\mathrm{cm^2\,g^{-1}}$,
at dwarf-galaxy velocities while suppressing scattering
at the higher velocities of galaxy groups and clusters
\cite{Sagunski:2020spe,Fischer:2023lvl}.
These constraints depend on the adopted halo models
and provide phenomenological criteria for viable
SIDM scenarios. However, astrophysical self-interactions
alone do not determine whether the observed dark matter
relic abundance is reproduced, motivating the
complementary cosmological analysis.

\begin{figure}
\centering
\includegraphics[width=0.92\linewidth]{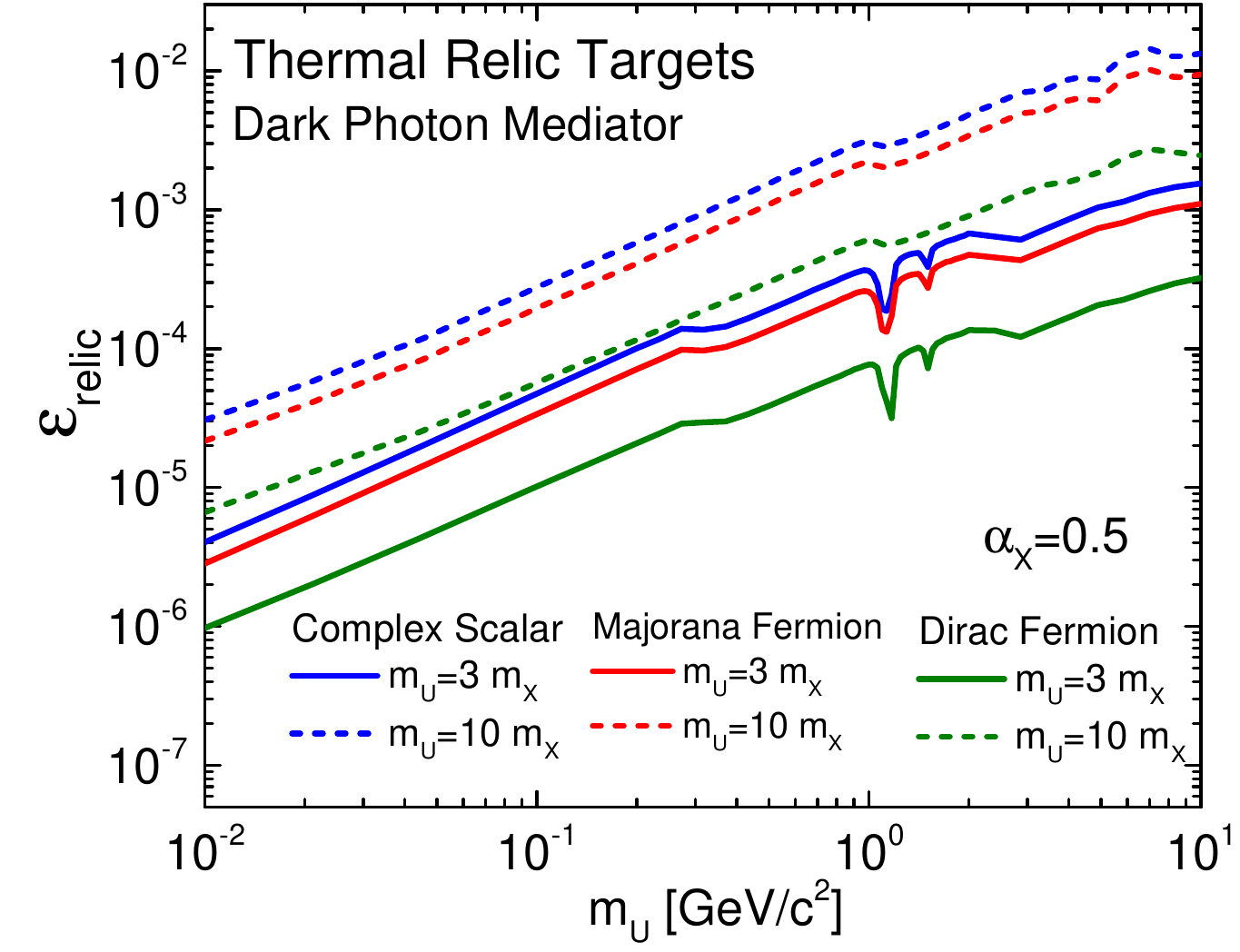}
\caption{Thermal relic target values of $\varepsilon$ versus mediator mass at $\alpha_\chi=0.5$, determined with \textsc{ReD-DeLiVeR} by imposing $\Omega_\chi h^2\simeq0.12$. Solid and dashed curves correspond to fixed $R=m_U/m_\chi=3$ and $10$, respectively; colors distinguish Dirac, Majorana, and complex-scalar DM.}
\label{fig:relic}
\end{figure}

\begin{figure*}
\centering
\includegraphics[width=0.46\textwidth]{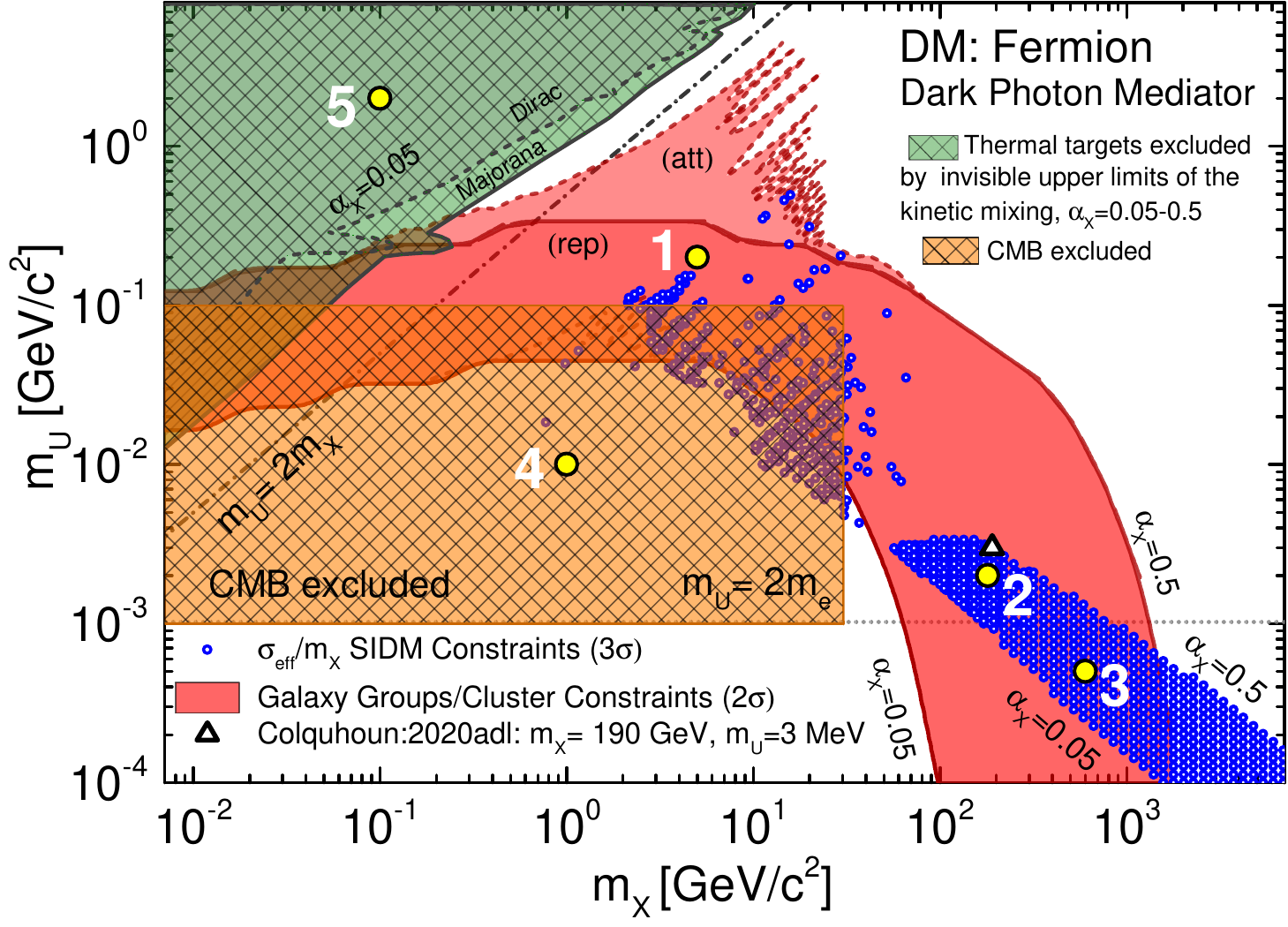}\hfill
\includegraphics[width=0.46\textwidth]{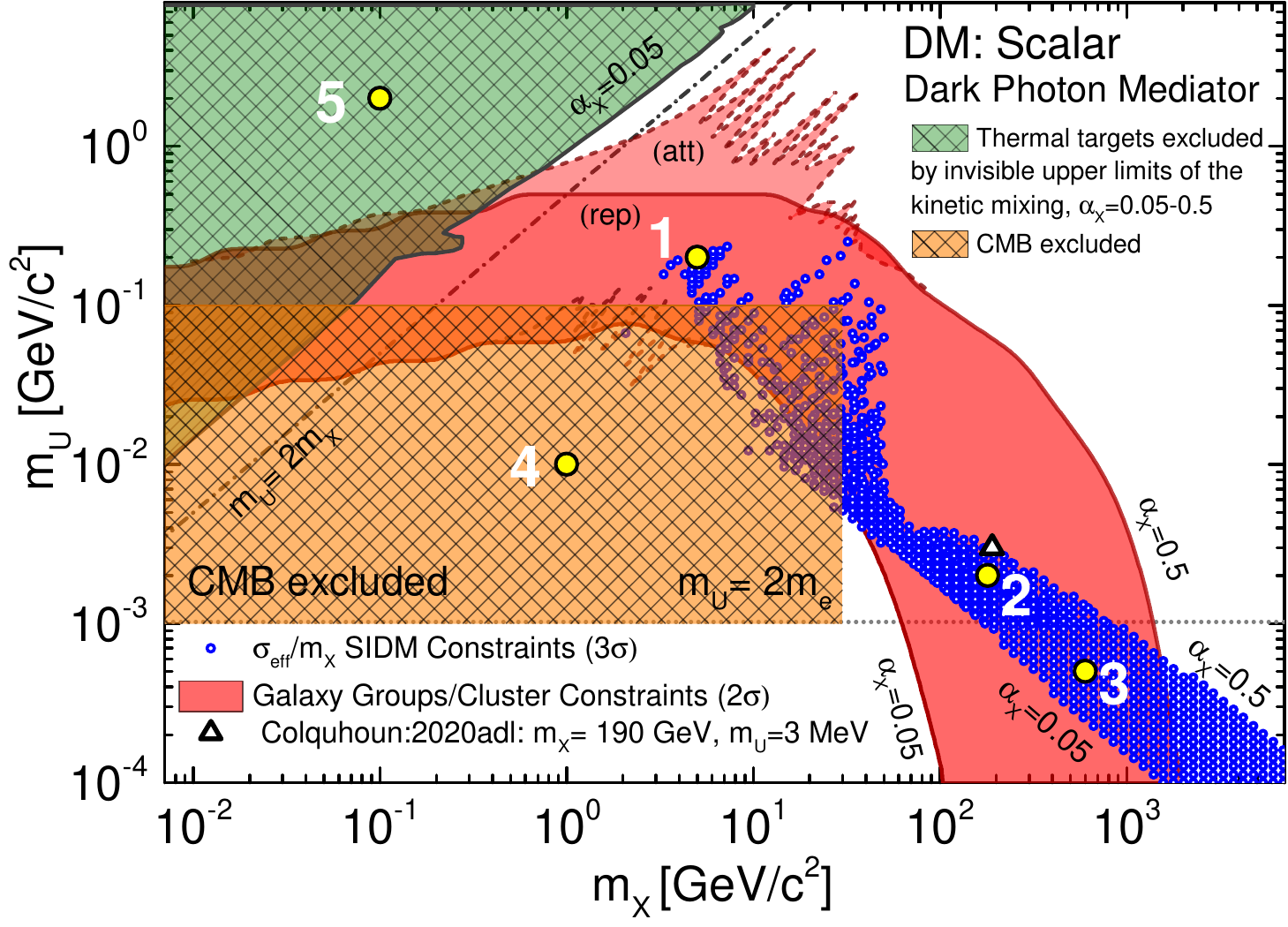}
\caption{Combined restrictions in the $(m_\chi,m_U)$ plane for fermionic (left) and complex-scalar (right) DM. Blue points indicate halo-selected SIDM scenarios, the red region marks the group/cluster criterion, orange hatching denotes a CMB-excluded domain, and green hatching denotes thermal relic targets excluded by PHSD invisible-regime mixing bounds. Lines show $m_U=2m_\chi$ and $m_U=2m_e$; labeled points BP1--BP5 identify representative examples.}
\label{fig:combined}
\end{figure*}

\section{Thermal relic targets and combined constraints}
The comoving abundance $Y=n_\chi/s$ evolves with $x=m_\chi/T$ according to
\begin{equation}
\frac{\mathrm dY}{\mathrm dx}=-\frac{s\langle\sigma v\rangle}{Hx}
(Y^2-Y_{\rm eq}^2),
\label{eq:boltzmann}
\end{equation}
where $s$ and $H$ are the entropy density and Hubble rate. We compute the thermal targets using \textsc{ReD-DeLiVeR}~\cite{Foguel:2024lca}, requiring $\Omega_\chi h^2\simeq0.12$~\cite{Planck:2018vyg}. For the elastic models considered here, the annihilation $\chi\bar\chi\to f\bar f$ through an $s$-channel $U$ produces different target curves for Dirac fermions, Majorana fermions, and complex scalars. The different velocity suppressions and mediator thresholds are incorporated in the numerical treatment. Dirac annihilation generally has an unsuppressed $s$-wave contribution, whereas the Majorana and complex-scalar realizations considered here have leading $p$-wave suppression. Therefore their thermal targets need not coincide even at identical masses and dark couplings. For the displayed fixed mass ratios $R=m_U/m_\chi=3$ and $10$, varying $m_U$ changes $m_\chi=m_U/R$ along each curve. Hadronic thresholds and resonances entering the mediator width also leave recognizable structures in the required mixing.

Figure~\ref{fig:relic} compares these thermal targets at fixed mass ratios $R=m_U/m_\chi$. For the same mediator mass and coupling, different DM spin assignments require different mixings to obtain the observed relic density. Comparing the required $\varepsilon^2_{\rm relic}$ with the PHSD upper limit $\varepsilon^2_{\rm lim}$ removes thermal scenarios for which the predicted mixing is too large. This comparison is conditional on the assumed elastic dark sector, the thermal history, and the treatment of the mediator branching fraction in the invisible regime. In particular, a projected PHSD limit based on a selected $C_U$ should not be presented as a direct experimental exclusion at a fixed confidence level.

We can now combine the three complementary probes
of the vector-portal model. Astrophysical observations
constrain the dark matter self-interaction strength,
thermal freeze-out determines the kinetic mixing
required to reproduce the relic abundance, and PHSD
provides an upper limit on the mixing from dielectron
production. Their combination allows us to identify
parameter regions satisfying all three requirements
within the adopted model assumptions.

The combined parameter planes are shown in Fig.~\ref{fig:combined}. The regions selected by velocity-dependent SIDM overlap only partly with those compatible with the thermal and laboratory requirements. Three illustrative viable benchmarks are: BP1, $(m_\chi,m_U)\simeq(5\,\mathrm{GeV},0.2\,\mathrm{GeV})$; BP2, $(180\,\mathrm{GeV},2\,\mathrm{MeV})$; and BP3, $(600\,\mathrm{GeV},0.5\,\mathrm{MeV})$. The last lies below the dielectron threshold $m_U=2m_e$ and thus cannot be directly probed through $U\to e^+e^-$. BP1 is instead in the visible regime with a sub-GeV mediator; BP2 illustrates the strongly hierarchical SIDM case for which the mediator is near the dielectron threshold. BP4 and BP5 illustrate excluded examples associated with CMB and invisible-PHSD criteria, respectively. The CMB overlay applies within the thermal and annihilation assumptions adopted for the scan; it should not be interpreted as a model-independent exclusion of this mass range.

\section{Conclusions}

We have investigated a vector-portal dark sector in which a
kinetically mixed dark photon mediates interactions between
Standard Model particles and dark matter. By combining
high-energy nuclear collisions, astrophysical self-interactions,
and cosmological relic abundance requirements, we have explored
the parameter space $(m_U,\varepsilon,m_\chi,\alpha_\chi)$
for Dirac fermion, Majorana fermion, and complex scalar
dark matter candidates.

Within the PHSD transport approach, we have considered
dark photon production through hadronic decays and partonic
annihilation, followed by the dielectron decay
$U\to e^+e^-$. The resulting constraints on the kinetic
mixing parameter extend to scenarios in which invisible
decays $U\to\chi\bar\chi$ are kinematically allowed.
In this regime, the reduction of the visible branching
fraction weakens the sensitivity of dilepton measurements,
with the suppression depending on the dark matter mass,
coupling strength, and spin.

The astrophysical analysis, performed with \textsc{CLASSICS},
shows that Yukawa-mediated interactions can produce
sizeable self-interaction cross sections at dwarf-galaxy
velocities while remaining suppressed at the larger
velocities characteristic of galaxy groups and clusters.
Complementary thermal relic calculations with
\textsc{ReD-DeLiVeR} determine the kinetic mixing
required to reproduce the observed dark matter abundance,
$\Omega_{\rm DM}h^2\simeq0.12$.

Combining these results allows us to identify regions
of the $(m_\chi,m_U)$ plane compatible with the different
requirements and regions excluded within the adopted
model assumptions. In particular, comparing thermal
relic targets with PHSD limits constrains part of the
invisible dark photon parameter space. We have also
identified representative benchmark scenarios involving
sub-GeV and MeV-scale mediators, illustrating the
complementarity of laboratory and astrophysical probes.

Our findings highlight the importance of combining
different observational scales when investigating
dark-sector physics. Heavy-ion dilepton measurements
provide direct sensitivity to mediators with
$m_U>2m_e$, whereas lighter mediators require
complementary searches and astrophysical observations.
Future improvements in the precision of dilepton spectra,
together with more accurate determinations of dark matter
self-interactions and thermal relic abundances, will
further refine these constraints and help identify
promising parameter regions for future experiments.

\section*{Acknowledgments}
A.W.R.J. acknowledges support from the Stiftung Giersch. We acknowledge DFG support through CRC-TR 211 (Project No.~315477589) and the CNRS--Helmholtz Dark Matter Lab, as well as computational resources from the Center for Scientific Computing at Goethe University Frankfurt. G.-W.Y. acknowledges the University of Trento and Provincia Autonoma di Trento (DARKTRACK, grant E63C22000500003) and INFN--CSN4 (FLAG).


\begin{thebibliography}{10}

\bibitem{Planck:2018vyg}
N.~Aghanim et~al.
\newblock {Planck 2018 results. VI. Cosmological parameters}.
\newblock {\em Astron. Astrophys.}, 641:A6, 2020.
\newblock [Erratum: Astron.Astrophys. 652, C4 (2021)].

\bibitem{Tulin:2017ara}
Sean Tulin and Hai-Bo Yu.
\newblock {Dark Matter Self-interactions and Small Scale Structure}.
\newblock {\em Phys. Rept.}, 730:1--57, 2018.

\bibitem{Kolb:1990vq}
Edward~W. Kolb and Michael~S. Turner.
\newblock {\em {The Early Universe}}, volume~69.
\newblock Taylor and Francis, 5 2019.

\bibitem{Holdom:1985ag}
Bob Holdom.
\newblock {Two U(1)'s and Epsilon Charge Shifts}.
\newblock {\em Phys. Lett. B}, 166:196--198, 1986.

\bibitem{Alexander:2016aln}
Jim Alexander et~al.
\newblock {Dark Sectors 2016 Workshop: Community Report}.
\newblock (FERMILAB-CONF-16-421), 2016.

\bibitem{Schmidt:2021hhs}
Ida Schmidt, Elena Bratkovskaya, Malgorzata Gumberidze, and Romain Holzmann.
\newblock {Constraints on the kinetic mixing parameter \ensuremath{\varepsilon}2 for the light dark photons from dilepton production in heavy-ion collisions in the few-GeV energy range}.
\newblock {\em Phys. Rev. D}, 104(1):015008, 2021.

\bibitem{Bratkovskaya:2022cch}
Elena Bratkovskaya, Ida Schmidt, Malgorzata Gumberidze, and Romain Holzmann.
\newblock {Search for dark photons in heavy-ion collisions}.
\newblock {\em Astron. Nachr.}, 344:e220104, 2023.

\bibitem{Jorge:2025gph}
A.~W.~Romero Jorge, E.~Bratkovskaya, T.~Song, and L.~Sagunski.
\newblock {Constraints on kinetic mixing of dark photons from dilepton spectra}.
\newblock {\em Phys. Rev. C}, 112(5):054905, 2025.

\bibitem{Cassing:2008sv}
W.~Cassing and E.~L. Bratkovskaya.
\newblock {Parton transport and hadronization from the dynamical quasiparticle point of view}.
\newblock {\em Phys. Rev. C}, 78:034919, 2008.

\bibitem{Cassing:2009vt}
W.~Cassing and E.~L. Bratkovskaya.
\newblock {Parton-Hadron-String Dynamics: an off-shell transport approach for relativistic energies}.
\newblock {\em Nucl. Phys. A}, 831:215--242, 2009.

\bibitem{Bratkovskaya:2011wp}
E.~L. Bratkovskaya, W.~Cassing, V.~P. Konchakovski, and O.~Linnyk.
\newblock {Parton-Hadron-String Dynamics at Relativistic Collider Energies}.
\newblock {\em Nucl. Phys. A}, 856:162--182, 2011.

\bibitem{Cassing:1999wx}
W.~Cassing and S.~Juchem.
\newblock {Semiclassical transport of particles with dynamical spectral functions}.
\newblock {\em Nucl. Phys. A}, 665:377--400, 2000.

\bibitem{Juchem:2004cs}
S.~Juchem, W.~Cassing, and C.~Greiner.
\newblock {Nonequilibrium quantum field dynamics and off-shell transport for $\phi^4$ theory in (2+1)-dimensions}.
\newblock {\em Nucl. Phys. A}, 743:92--126, 2004.

\bibitem{Cassing:2007yg}
W.~Cassing.
\newblock {QCD thermodynamics and confinement from a dynamical quasiparticle point of view}.
\newblock {\em Nucl. Phys. A}, 791:365--381, 2007.

\bibitem{Moreau:2019vhw}
Pierre Moreau, Olga Soloveva, Lucia Oliva, Taesoo Song, Wolfgang Cassing, and Elena Bratkovskaya.
\newblock {Exploring the partonic phase at finite chemical potential within an extended off-shell transport approach}.
\newblock {\em Phys. Rev. C}, 100(1):014911, 2019.

\bibitem{Linnyk:2015rco}
O.~Linnyk, E.~L. Bratkovskaya, and W.~Cassing.
\newblock {Effective QCD and transport description of dilepton and photon production in heavy-ion collisions and elementary processes}.
\newblock {\em Prog. Part. Nucl. Phys.}, 87:50--115, 2016.

\bibitem{RomeroJorge:2026jdq}
A.~W. Romero~Jorge, L.~Sagunski, Guan-Wen Yuan, T.~Song, and E.~Bratkovskaya.
\newblock {Combined constraints on dark photons from high-energy collisions, cosmology, and astrophysics}.
\newblock {\em Phys. Rev. D}, 113(5):055052, 2026.

\bibitem{Colquhoun:2020adl}
Brian Colquhoun, Saniya Heeba, Felix Kahlhoefer, Laura Sagunski, and Sean Tulin.
\newblock {Semiclassical regime for dark matter self-interactions}.
\newblock {\em Phys. Rev. D}, 103(3):035006, 2021.

\bibitem{Fischer:2023lvl}
Moritz~S. Fischer, Lenard Kasselmann, Marcus Br{\"u}ggen, Klaus Dolag, Felix Kahlhoefer, Antonio Ragagnin, Andrew Robertson, and Kai Schmidt-Hoberg.
\newblock {Cosmological and idealized simulations of dark matter haloes with velocity-dependent, rare and frequent self-interactions}.
\newblock {\em Mon. Not. Roy. Astron. Soc.}, 529(3):2327--2348, 2024.

\bibitem{Sagunski:2020spe}
Laura Sagunski, Sophia Gad-Nasr, Brian Colquhoun, Andrew Robertson, and Sean Tulin.
\newblock {Velocity-dependent Self-interacting Dark Matter from Groups and Clusters of Galaxies}.
\newblock {\em JCAP}, 01:024, 2021.

\bibitem{Foguel:2024lca}
Ana~Luisa Foguel, Peter Reimitz, and Renata~Zukanovich Funchal.
\newblock {Unlocking the inelastic Dark Matter window with vector mediators}.
\newblock {\em JHEP}, 05:001, 2025.

\end{thebibliography}

\end{document}